%% file: main.tex
\documentclass[10pt,letterpaper]{article}
\usepackage[margin=0.85in]{geometry}
\usepackage[T1]{fontenc}
\usepackage{lmodern,microtype}
\usepackage{amsmath,amssymb,graphicx,booktabs,longtable,array}
\usepackage[table]{xcolor}
\usepackage{enumitem}
\usepackage[numbers,sort&compress]{natbib}
\usepackage{url,seqsplit}
\usepackage[colorlinks=true,linkcolor=blue!45!black,citecolor=blue!45!black,urlcolor=blue!45!black]{hyperref}
\usepackage{caption,placeins,fancyhdr}
\setlist{nosep,leftmargin=1.5em}
\newcommand{\ev}[1]{\textsuperscript{\textsf{\scriptsize [#1]}}}
\newcommand{\bfref}{\textsc{Original Transformers BF16 CPU}}

\title{\vspace{-1em}LongevityEdge: CPU-Only Deployment of a\\Longevity-Specialized Language Model on a Consumer Laptop}
\author{Bowen Xu\\[2pt]\small Department of Biology, Stanford University, Stanford, CA, USA\\\small Correspondence: \href{mailto:bxu666@stanford.edu}{bxu666@stanford.edu}}
\date{November 2026}
\hypersetup{pdftitle={LongevityEdge: CPU-Only Deployment of a Longevity-Specialized Language Model on a Consumer Laptop},pdfauthor={Bowen Xu}}
\begin{document}
\maketitle
\begin{abstract}
Local deployment of a released aging-specialized language model must preserve scientific predictions while exposing the resource limits of complete biological inputs. We study Qwen3-1.7B-Longevity on one approximately 32-GB consumer laptop using CPU-only execution and the official LongevityBench tasks of Zhavoronkov et al. LongevityEdge provides bounded local inference; Longevity Harness connects source-linked scientific evidence, deterministic tools and experiment orchestration to auditable execution. The official-task fidelity path and the separately evaluated evidence workflows are distinguished. Of 728 official mini records, 537 fit an 8192-token context with 512 output positions reserved. The four remaining long-omics task groups contain 191 records (26.24\%) but account for 85.55\% of all mini input tokens. This is input-load concentration, not a measured fraction of CPU time, and motivates full-feature context qualification and prefill research. A frozen paired pilot compares the published checkpoint loaded as BF16 by Transformers on CPU with a third-party GGUF F16 conversion executed by llama.cpp on CPU. All 13 input-token sequences match; 12/13 output-token sequences match. Frozen proxy scoring finds both paths correct on 7/10 classification examples. The 2--7-token outputs include EOS. Three regressions retain separate units; only one age prediction differs, with absolute errors of 2 and 0 years. These observations support initial deployment fidelity, not 17-task equivalence or scientific noninferiority. Separately, native and AppContainer GGUF F16 paths each complete one official 5003-token Olink input within 600 seconds and return the same two selected tokens; this engineering commissioning is unscored. Separate evidence-workflow studies establish no reliable net scientific gain from the small model. Repeated engineering measurements reduce callback cost in all six matched pairs but improve end-to-end time in only three. We contribute a coupled scientific-workflow and deployment system, full-input workload accounting, and explicit quality and resource boundaries; we neither train the released model nor introduce LongevityBench.
\end{abstract}

\section{Introduction}
Specialized language models offer a practical route to bringing domain-oriented interfaces closer to researchers' data and workflows. In aging biology, however, a successful local deployment should do more than start an inference server or produce fluent biomedical text. It should accept the intended scientific input without silently deleting features, preserve predictions relative to a clearly identified reference implementation, and terminate with inspectable evidence when memory, context, or time limits prevent completion.

Qwen3-1.7B-Longevity and LongevityBench make this question concrete. The original LongevityBench authors provide specialized models, a benchmark spanning aging-related data tasks, and LongevityClaw, an aging-research agentic platform \citep{zhavoronkov2026benchmark,longevitymodel,longebench,longeclaw}. Our work uses these contributions rather than proposing a replacement benchmark or claiming the original model, its training, or its local-use concept. We ask a narrower deployment question: \emph{on an ordinary laptop without GPU inference, how closely does a CPU GGUF F16 implementation preserve the behavior of the published checkpoint loaded through Transformers as BF16, and what resource and input limits constrain that claim?}

The workload itself is a central deployment finding. Among 728 official mini inputs, four long-omics task groups contribute 191 records (26.24\%) and 85.55\% of the rendered input-token load, while the other 537 records fit the current 8192 context with a 512-token output reserve.\ev{W02} Consequently, short-input deployment alone leaves a substantial scientific-input boundary unresolved. This token accounting prioritizes complete-feature retention, long-input prefill, and measured resource qualification; it does not establish how total CPU time is distributed across the benchmark.

There are several reasons that an apparently simple comparison can be misleading. Published weight storage precision need not equal runtime precision. A configuration flag suggesting tied embeddings does not by itself identify the output tensor actually used after loading. Short prompts can fit a local context while the same benchmark's structured measurements do not. Matching outputs can reproduce an incorrect answer, and a timeout contains no scored scientific prediction. Finally, a reduction inside an inference callback need not reduce total task latency when initialization, prefill, inference, and monitoring all contribute.

We address these issues through three contributions: (i) LongevityEdge's bounded CPU-only deployment with identified model and effective-head semantics, coupled to Harness's source-linked scientific workflow, deterministic checks, evidence-to-execution bridge and auditable orchestration; (ii) complete-input accounting across the 17 official tasks and a frozen BF16-CPU/GGUF-F16-CPU fidelity pilot; and (iii) all-repeat engineering measurements that distinguish callback costs from end-to-end task completion. The evidence workflow is implemented and exercised separately from the official-task pairing. Auxiliary closed workflow studies provide a secondary boundary: local availability does not establish incremental scientific utility from the small model.

The work is an empirical deployment and reproducibility study. It is not a new general inference algorithm, a first demonstration of CPU language-model inference, or a claim of comprehensive aging expertise. Its quality constraint is prediction preservation relative to an identified implementation of a published model, rather than speed in place of scientific correctness.

\section{Related Work and Attribution}
\paragraph{Released aging models and interfaces.}
\citet{zhavoronkov2026benchmark} introduce LongevityBench and five fine-tuned aging models spanning nominal sizes 0.6B--9B. The original LongevityBench model-family release identifies Qwen3-0.6B-Longevity, Qwen3-1.7B-Longevity, Qwen3.5-9B-Longevity, LFM2-1.2B-Longevity, and LFM2-2.6B-Longevity \citep{longevityfamily,longevitysite}. The Qwen variants and Liquid AI LFM2 variants are different base-model families, not precision variants of one checkpoint. The family list is cross-checked against author-maintained releases; direct publisher full-text access was unavailable during this revision, so we do not infer unverified training or inference settings from the family names. Our first-stage choice of Qwen3-1.7B follows the already frozen checkpoint, complete local execution evidence, and feasibility of matching BF16 CPU and GGUF F16 inputs. It is not a claim that 1.7B is superior to, or faster than, the 1.2B LFM2 model. We have not tested LFM2.

LongevityClaw is an aging-research agentic platform developed in the original LongevityBench ecosystem \citep{longeclaw}. Its public implementation documents scientific tools, biological-clock workflows, agent orchestration and configurable model connections, including local-model use. Harness shares the evidence/tool-workflow motivation; the implementation examined here emphasizes source/field provenance, deterministic condition checks and bounded evidence-to-runtime linkage. This comparison does not assume those features are absent from LongevityClaw. We credit that prior platform and evaluate a narrower deployment-fidelity question; we do not claim to introduce local aging-model access or validate LongevityClaw's scientific outputs. The released model, its training, the benchmark, third-party GGUF conversion, and llama.cpp are upstream contributions.

\paragraph{CPU deployment and resource accounting.}
CPU-only medical-domain deployment already has direct precedents. \citet{medlocalgpt} reports llama.cpp-based CPU execution of quantized open models in a rehabilitation-medicine application, with latency, throughput, and memory observations on several CPU environments. The study's stated evaluation emphasizes performance and leaves qualitative clinical quality outside scope. Our narrower single-laptop study instead pairs a specific released aging model across two implementations on identical official biological inputs; it does not claim a broad hardware comparison. Existing llama.cpp guidance covers thread oversubscription, CPU placement and execution options \citep{llamacpp,llamaperformance}. The affinity and binding studies here apply established techniques and expose their limits. Process budgets, fresh resource checks, and operating-system isolation are deployment controls, not new inference algorithms.

\paragraph{Domain quality under compression and conversion.}
BioMistral evaluates biomedical language models on medical QA and also studies quantized and merged variants \citep{biomistral}. CMedBench explicitly joins compressed medical-model quality and computational efficiency across multiple evaluation dimensions \citep{cmedbench}. These studies motivate evaluating domain behavior alongside memory and speed, rather than assuming low precision preserves scientific usefulness. Their medical QA tasks and compression designs differ from our structured aging-data inputs and BF16-to-GGUF F16 cross-backend comparison. The latter changes format, runtime precision and backend together, so a discrepancy cannot be assigned solely to quantization. Identical predictions also need not be correct predictions.

Qwen3 supports thinking and non-thinking modes \citep{qwen3}; we freeze non-thinking rendering and greedy decoding. Transformers and PyTorch supply the CPU reference \citep{transformers,pytorch}, while llama.cpp supplies native CPU inference and GGUF support \citep{llamacpp}. We use a publicly released third-party conversion \citep{ggufrelease}, not a new conversion or numerical format. The original authors' complete evaluation settings and full evaluator remain unverified in our freeze; none of these citations substitutes for reproducing that protocol.

\paragraph{Prediction fidelity and scientific tools.}
Aggregate accuracy can conceal offsetting correct-to-wrong and wrong-to-correct transitions; \citet{dutta2024} explicitly motivate examining such flips. Work on numerical nondeterminism shows that greedy outputs can change with arithmetic and system configuration \citep{yuan2025}; quantization studies jointly examine numerical formats, quality and deployment cost \citep{kurtic2025,kurt2026}. Biomedical quantization and on-device clinical reasoning evaluations address related quality/resource questions in different models and hardware \citep{zhan2025,nissen2025}. These precedents motivate our paired correctness and error reporting; they do not identify the cause of any particular discrepancy here. LongevityBench's earlier bioRxiv release \citep{longevitybiorxiv} precedes the Cell publication and is not substituted for our frozen 17-task dataset revision. Scientific tool systems such as ChemCrow \citep{chemcrow} already combine models with domain tools. We evaluate the implemented workflow's evidence traceability and utility without treating tool routing or additional model roles as scientific novelty by themselves.

\section{System and Reproducibility}
\label{sec:system}
\subsection{Responsibilities and execution boundaries}
\begin{figure}[t]
\centering\includegraphics[width=\linewidth]{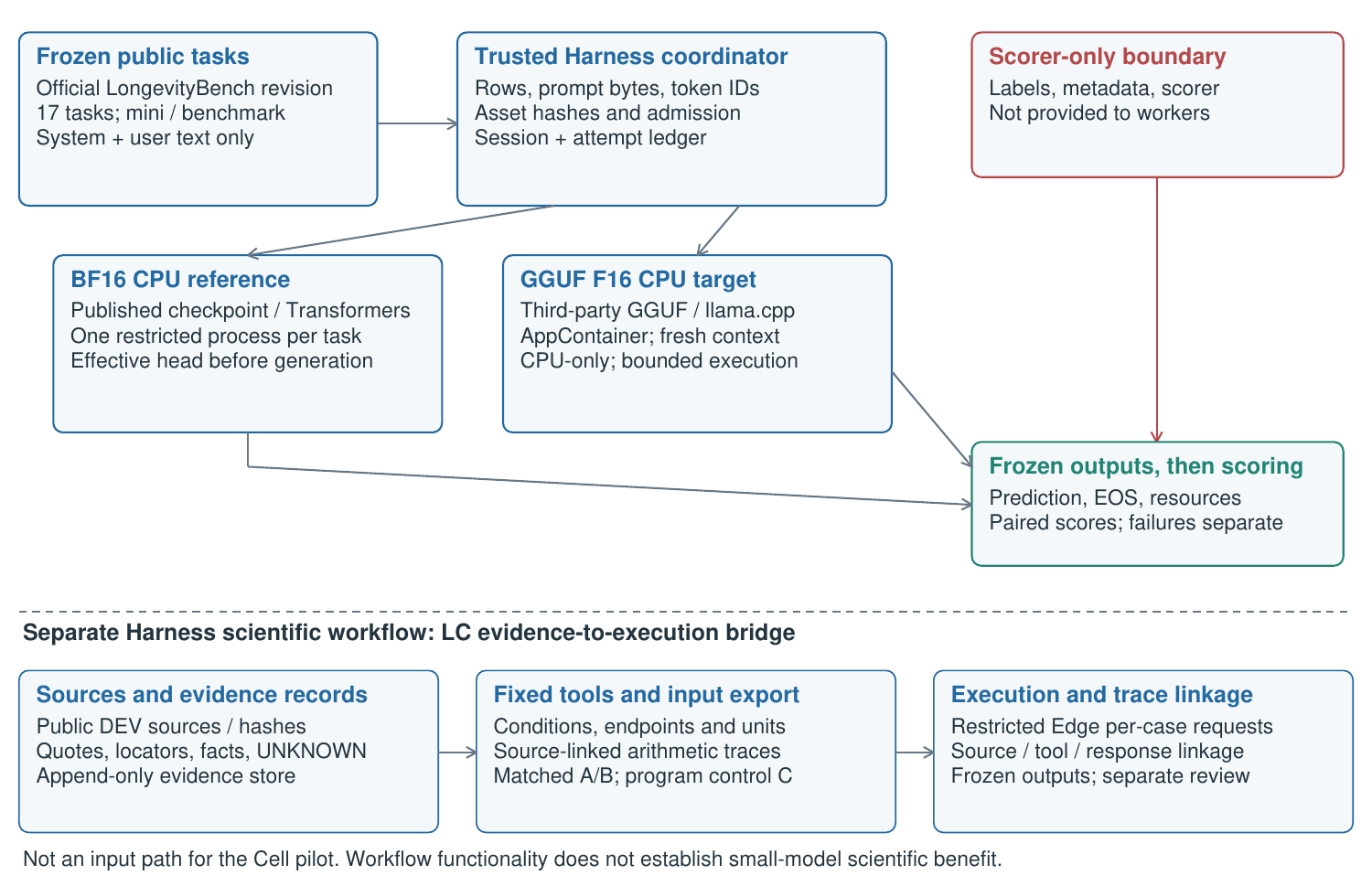}
\caption{Two implemented system paths. Upper panel: official Cell fidelity pairing, with equal model inputs and coordinator-only references. Lower panel: separate Harness source/evidence and fixed-tool workflow exercised in LC; SCI\_S1 uses common public evidence/arithmetic cards. These workflow features are not added retrospectively to the Cell inputs. E10 profiling is a separate ordinary-process study. Sources: F01--F04, M01--M02, WF01--WF10.}
\label{fig:system}
\end{figure}

Harness is the scientific-workflow system; Edge is the bounded local-inference system. Their implemented roles extend from scientific sources and deterministic checks to execution and evaluation, while each study uses an explicitly delimited path. We denote the local Qwen3-1.7B-Longevity model by L and the general-model service \texttt{glm-5.3-flash} by G. A scientific reference label (sometimes called Gold in artifacts) is distinct from human-approved scientific evidence. The official-task pilot, auxiliary scientific workflows and engineering commissioning are separate studies. Figure~\ref{fig:system} shows the boundary: the inference process receives an input-only package, not the benchmark's assistant answer, scoring code, metadata labels, or other model arms' outputs. The coordinator freezes outputs before consulting the reference for scoring.

\paragraph{Harness scientific evidence workflow.}
Harness implements content-linked \texttt{SourceRecord} observations and field-level \texttt{EvidenceRecord}s, retaining source versions, payload hashes, quotes, locators and unknown values in an append-only evidence store.\ev{WF01--WF02} Its LC bridge imports frozen public DEV sources, binds excerpts and facts to source identities, and exports a single-case input-only packet. Fixed tools check finite arithmetic, units, endpoints, controls and condition differences; their traces retain operands and source references. These structural checks do not certify citation entailment, causal comparability or missing scientific facts. The exported evidence records explicitly retain unverified semantic status.\ev{WF03--WF05}

The bridge prepares matched evidence-only, tool-assisted and no-model controls for LC (lifespan-intervention evidence comparability). SCI\_S1 denotes the separate four-case Harrison/Miller evidence-integration pilot. Its offline mock-response ledger path is distinct from the later real LC run, whose frozen linkage joins source IDs, task/request identities, tool traces, program results and response slots; the execution ledger persists per-slot permissions and attempt budgets.\ev{WF06--WF08} SCI\_S1 separately implements common public evidence and arithmetic cards with isolated role inputs and untrusted L suggestions for G to check.\ev{WF09--WF10} Neither path promotes model prose automatically to verified evidence. These are implemented research-workflow functions, not proof of a positive small-model contribution: Sections~\ref{sec:limitations} and Appendix~\ref{app:negative} retain the negative results and AI-review limitations.

\paragraph{Official-task pairing path.}
The official-task pilot uses Harness task selection, matched input construction, reference isolation, scoring and attempt accounting. It does \emph{not} use the LC intervention-evidence store or derived tool traces as model inputs. The evidence workflows and their utility evaluations are separate from the BF16/GGUF deployment-fidelity comparison. Edge supplies the local inference entry point, native backend integration and runtime observations for the relevant execution paths.

For the official-task pilot, a trusted Windows controller directly creates one restricted worker per task. AppContainer is an operating-system isolation mechanism \citep{appcontainer}; our claims concern its tested use, not an unconditional security guarantee. The launch uses zero additional capabilities, child-process prevention, an explicit three-handle standard-I/O inheritance list, and a job with one active process and kill-on-close. The host verifies the actual process and token, holds non-inherited outer-directory and startup-asset leases, and binds the approved request, policy, and session. Worker access is confined to its private approved assets and output location.

Model and native-DLL identities are checked against frozen hashes and final-staging file identities. Synthetic denied targets are probed in the same process after loading and after generation. The completed official-task outputs have 52 corresponding post-load/post-generation stages across 26 executions.\ev{F04} This supports the recorded access boundary; it does not demonstrate arbitrary exploit resistance, universal filesystem secrecy, or KV-reset equivalence. Fresh process/context isolation is distinguished from a reset-and-replay experiment, which is not claimed.

\subsection{Hardware and model identity}
The measured machine is an ASUS Zenbook 14 UX3405MA with an Intel Core Ultra 9 185H, 16 physical cores and 22 logical processors, approximately 32\,GB installed RAM, and Windows 11. The frozen inventory reports 33,687,597,056 OS-visible memory bytes (31.37\,GiB). The machine has graphics hardware, but the reported inference paths run on CPU, with no GPU offload or RPC backend.\ev{H01,F04,E04} This is a single-device study, not evidence across a population of laptops.

The reference is \bfref{}, not a GPU reference. The published checkpoint stores F32 tensors and is loaded as BF16 with Transformers 5.1.0 and PyTorch 2.8.0+cpu. Its configuration contains a tying setting, while the saved head and embedding tensors are distinct. We verify the \emph{effective} BF16 head and embedding after loading, including their separate storage and tensor hashes, rather than inferring the loaded state from that flag. A suitable NVIDIA reference was unavailable; CPU Transformers preserves the published checkpoint and loading implementation as the actual reference, while changing the execution device from a possible GPU reference. BF16 and IEEE F16 are distinct 16-bit formats with different exponent and significand ranges; neither backend nor arithmetic effects are isolated by this comparison. Thirteen completed reference runs preserve the same head and embedding identities.\ev{M01,F01} No manual retying, output-head replacement, or whole-model FP32 fallback is used.

The target is the third-party GGUF F16 artifact executed through the frozen llama.cpp-based CPU backend. F16 denotes the release format, not a claim that every metadata or tensor element is uniformly 16-bit. The original-checkpoint/GGUF comparison changes runtime precision, representation, and implementation together. It therefore cannot attribute a difference exclusively to quantization. Table~\ref{tab:configuration} and Appendix~\ref{app:identity} fix the reproduction scope.

\begin{table}[t]
\centering\small
\caption{Scientific pilot configuration. These values describe completed runs, not a claim to the original paper's exact evaluation settings. Sources: M01--M02, F01--F04.}
\label{tab:configuration}
\begin{tabular}{p{0.24\linewidth}p{0.33\linewidth}p{0.32\linewidth}}
\toprule Property & Published-checkpoint reference & GGUF target\\\midrule
Device / runtime & CPU; Transformers BF16 & CPU; llama.cpp GGUF F16\\
Input & \multicolumn{2}{l}{Identical official system/user text, rendered prompt, and token IDs}\\
Generation & \multicolumn{2}{l}{Thinking off; greedy; 8192 context; at most 512 output tokens}\\
Stop rule & \multicolumn{2}{l}{Caller EOS IDs 151643 and 151645; no grammar or sampling mask}\\
Threads / affinity & \multicolumn{2}{l}{Six threads; logical processors [0,1,2,3,4,5]}\\
Cache & Config \texttt{use\_cache=false}; frozen generation uses cache & F16 KV; new context per task\\
Total process limit & 600\,s initially; 2400\,s for authorized longer runs & 600\,s\\
Admission & Physical RAM and commit headroom each $\geq16.5$\,GiB & Each $\geq8{,}230{,}429{,}440$ bytes, or higher configuration budget\\
Safety & \multicolumn{2}{l}{Stage-specific checks; original reserve/stop rules; no forced OOM}\\
\bottomrule\end{tabular}
\end{table}

The distinction between the stored configuration and actual generation cache is deliberate: the checkpoint has \texttt{use\_cache=false}, whereas the frozen reference execution explicitly uses the validated cache-enabled generation path. This is disclosed as a reproduction setting, not hidden by changing the checkpoint. The head receipt also preserves missing, unexpected, and mismatched-key diagnostics. Implementation fixes to receipts and host assertions do not constitute scientific innovations.

\subsection{Deadlines, accounting, and evidence cut-off}
Deadlines start at process creation and include startup, authorization, loading, prefill, decode, probes, and exit. Stage transitions never restart the clock. A generation permit, completed response, EOS completion, and scored answer are different ledger events. Incomplete execution is not converted to a wrong scientific answer. A timeout's last durable token counter is only an observed lower bound.

This manuscript recomputes presentation values from frozen outputs and audits, principally the Cell audit at \texttt{f017eac}, the official-input freeze at \texttt{b1364a7}, the E10 matched-profile v5 and affinity freezes, and the closed scientific-workflow records. The study's source catalogue contains logical file names, versions, commits where verified, SHA-256 hashes, and calculation rules. Local absolute paths are kept in a coordinator-only receipt file and excluded from the release candidate. Edge records without a separately verified Git commit are identified by their frozen version and SHA rather than an unverified Git commit.

\section{Aging Workloads: Full Inputs and Context Eligibility}
\label{sec:workloads}
We use the original LongevityBench authors' public \texttt{benchmark} and \texttt{mini} subsets at one dataset revision, containing 25,457 and 728 records respectively across the same 17 formal tasks.\ev{W01--W02} The \texttt{extra} subset is excluded. The mini records retain their source-row associations; they are a public subset, not a new external validation cohort. We make no claim that the evaluated model never encountered these data during training.

The task families include clinical age and mortality prediction, DNA-methylation age tasks, transcriptomic age tasks, proteomic age tasks, gene-expression-related labels, and lifespan-intervention prediction. These are not interchangeable forms of omics analysis. Some inputs contain structured measurement features, such as normalized protein values or expression-derived quantities. Others contain ranked genes, pathway features, gene-function descriptions, or discrete labels. We do not describe OpenGenes textual questions as raw RNA-seq processing, or the use of supplied measurements as analysis of raw sequencing or mass-spectrometry files.

Each model input contains only the approved system/user messages. Assistant references, follow-up fields, metadata labels, and scoring material are isolated. We count the actual frozen Qwen-tokenized rendered input, including the non-thinking chat template, and reserve 512 output positions. Eligibility at capacity $C$ is
\[
 I_i(C)=\mathbf{1}\{n_i^{\mathrm{input}}+512\leq C\}.
\]
No record is made eligible by truncating a feature list or summarizing an evidence field.

\begin{figure}[t]
\centering\includegraphics[width=\linewidth]{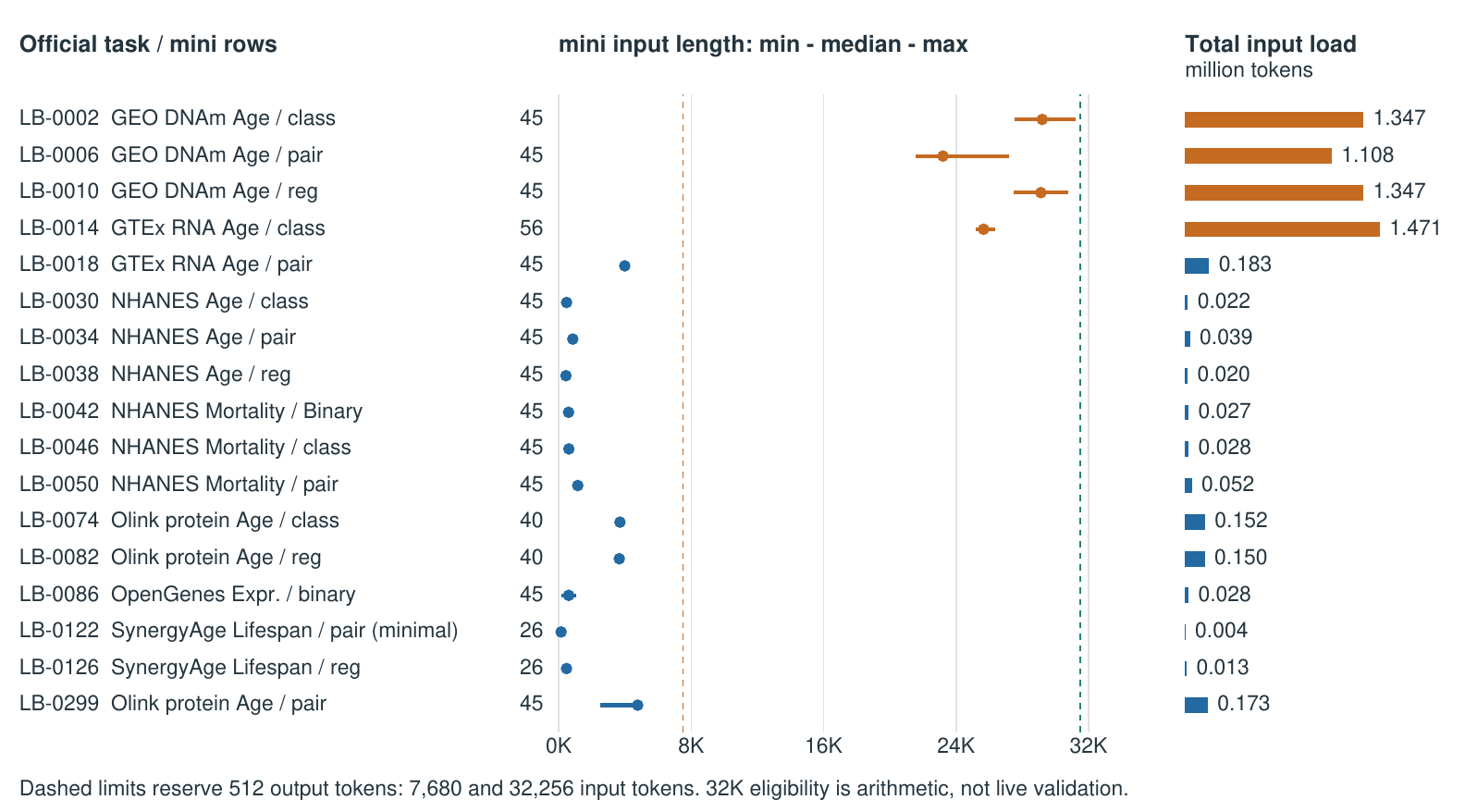}
\caption{All 17 official mini tasks: full-input token ranges, medians, and summed token load. The 8192-token runtime can admit 537/728 rows from 13 complete task groups with a 512-token output reservation. Blue groups fit 8K; orange groups do not. No input is shortened. Arithmetic 32K eligibility is not evidence of measured memory safety or completed long-context inference. Sources: W01--W02; all task counts appear in Appendix~\ref{app:workloads}.}
\label{fig:workloads}
\end{figure}

At 8192, 537 of 728 mini records fit, covering 13 entire task groups; 191 do not. The excluded groups are the three GEO DNA-methylation age formulations and GTEx RNA age multiclass. Together they contain 191/728 records (26.24\%) and 5,272,420/6,162,900 input tokens (85.55\%).\ev{W02} This concentration reflects the length of the supplied feature representations. It is not a measured prefill-time, end-to-end-time, or energy share; such attribution would require actual execution of those inputs. It motivates investigating long-input prefill and memory qualification while preserving the original scientific features. The mini contains 6,162,900 input tokens in aggregate, and its largest input has 31,979 tokens, requiring 32,491 positions with the reservation. At 32,768, all mini records fit by this arithmetic. The full benchmark has 89,227,819 input tokens; 23,057/25,457 fit at 8192 and 25,453/25,457 fit at 32,768. Four full-benchmark records still exceed that capacity: the largest input is 32,465 tokens, requiring 32,977 with the reservation.\ev{W02} Thus even a nominal 32K context does not automatically cover every original task record.

Context eligibility and experimental readiness are separate. The commissioning labels C01/C02 denote the short-context native/Edge slots; C03/C04 denote the unexecuted long-context counterparts. E11 accepted an extended-context authorization contract in no-model tests, but its actual pre-load 32K resource qualification remains \texttt{NOT\_VALIDATED}. No measured 32K OOM, successful full-input run, or 600-second failure follows from this contract result. A separately frozen S commissioning now documents one complete 5003-token official Olink input in the 8192 context (Section~\ref{sec:s8k}); it does not establish 32K qualification. C03/C04 remain \texttt{NOT\_EXECUTED}; no 32K output or memory-safety result is included.

Reference quality also constrains interpretation. The frozen audit identifies four mini assistant/follow-up label disagreements in GEO records (44 in the full benchmark); none is among the 13 pilot rows. Participant, donor, study, and repeated-experiment dependencies are incompletely resolved, and some proteomics provenance is anonymous in the supplied source. These are limitations of an evaluation claim, not permission to change model inputs or select favorable labels. We retain the published task definitions and report the proxy evaluator's scope.

\section{Deployment Fidelity Pilot}
\label{sec:fidelity}
\subsection{Selection and evaluation}
One mini record was fixed for each of the 13 wholly eligible task groups using a predeclared hash order, producing 13 rows and an immutable execution order. Selection did not use model outputs, reference correctness, or a short-answer preference. Each pair used the same complete official input, first on the original BF16 CPU reference and then on the GGUF F16 CPU target. The final input token sequences match for all 13 pairs. The Transformers caller renders and tokenizes the official messages, verifies every ID against the frozen sequence, then feeds that sequence to the model. The GGUF caller independently tokenizes the rendered bytes with the native tokenizer, requires exact equality, and generates from the verified frozen IDs. Matching is therefore checked at each runtime, not inferred only from template names.

We use the frozen \texttt{scorer\_proxy\_v1}; an exact public implementation of the original LongevityBench authors' full official evaluator was not established during the freeze. Classification requires an unambiguous complete class response; regression requires a finite numerical response under the task's frozen unit rule. The proxy accepts only a complete legal uppercase class label, or a complete finite number (with an optional percent suffix only for a percent task); it strips only verified terminal EOS representations. Invalid responses receive no scientific score and are reported through coverage; a budget-ended prefix is not an eligible complete answer. Scientific comparison is performed only after both outputs are frozen. The full official evaluator's parsing and invalid-output behavior remain UNVERIFIED, so their exact difference from this proxy cannot be specified. The dataset/model release paths and public LongevityClaw tree were checked again on 31 October 2026; the latter's \texttt{target\_scoring.py} concerns target prioritization, not a verified full benchmark evaluator. Unsuccessful retrievals are distinguished from inspected files in the reference record. This is not a reproduction of the Cell leaderboard.

The units of analysis are the 13 selected task rows, not all output tokens or rubric items. They span five source families: NHANES (6), Olink (3), SynergyAge (2), GTEx (1) and OpenGenes (1). Shared participants, experiments or source studies may induce dependence; these are not 13 independent biological datasets, and row-level cluster independence is unresolved. We report task-specific scores, validity, and agreement without treating heterogeneous tasks as a statistically exchangeable sample. The exploratory constant-A comparator applies only to classification tasks where A is a legal answer. It is an analysis baseline, not a new model run.

\subsection{Predictions and errors}
Table~\ref{tab:pilot} presents every pair. Outputs contain only 2--7 selected tokens including EOS, so this tests short answers rather than long-generation fidelity. Output token sequences, including the selected EOS, agree in 12/13 pairs; parsed predictions also agree in 12/13. In the 10 classification pairs, correctness agrees in every case: seven are correct in both implementations and three are wrong in both. There is no BF16-correct/GGUF-wrong pair and no reverse correctness transition. The constant-A baseline is correct on 4/10. The model's observed class predictions include A, B, and D, so the result is not explained by a literal constant-A output rule.\ev{F01}

\begin{table}[t]
\centering\small
\caption{All selected official rows. For classification, the score column gives correctness (BF16/F16); for regression it gives absolute error in the stated unit. Values from different regression units are not pooled. Tokens equal tests the entire output sequence, not only its parsed answer. Sources: F01 and the 26 frozen responses.}
\label{tab:pilot}
\begin{tabular}{rrrcccrcc}
\toprule Pair & Task & Input & Reference & BF16 & F16 & Score/AE & Unit & Tokens equal\\\midrule
\input{tables/cell_rows.tex} 
\bottomrule\end{tabular}
\end{table}

The three regressions are reported separately. For NHANES age regression (LB-0038), BF16 predicts 31 and GGUF F16 predicts 33 against a reference of 33 years: absolute errors are 2 and 0 years. This is the only unequal token sequence. For Olink age regression (LB-0082), both predict 46 against 49 years, yielding 3 years absolute error. For SynergyAge regression (LB-0126), both predict the recorded 60\% lifespan effect, with zero percentage-point error. One observation per regression task cannot establish a distributional MAE comparison or a generally beneficial precision effect.

All 26 selected responses reach EOS and are valid under the proxy parser, without output-budget truncation. This is selected-output coverage, not the historical generation-attempt success rate. The ledger contains 27 generation attempts: an earlier BF16 attempt for pair 3 reached its 600-second deadline without a scored answer. That record is retained and unscored. After that observed long-prefill timeout, an explicitly authorized replacement completed under a 2400-second process limit; the same longer BF16 allowance was then authorized for pairs 4--13. This was an amendment after an engineering failure, not an original 2400-second allowance for every run. GGUF remained limited to 600 seconds. The successful totals are 13/14 BF16 attempts and 13/13 GGUF attempts.\ev{F03} No failed record is relabelled as a scientific error or removed to improve completion statistics.

\subsection{Resource observations and interpretation}
\begin{figure}[t]
\centering\includegraphics[width=\linewidth]{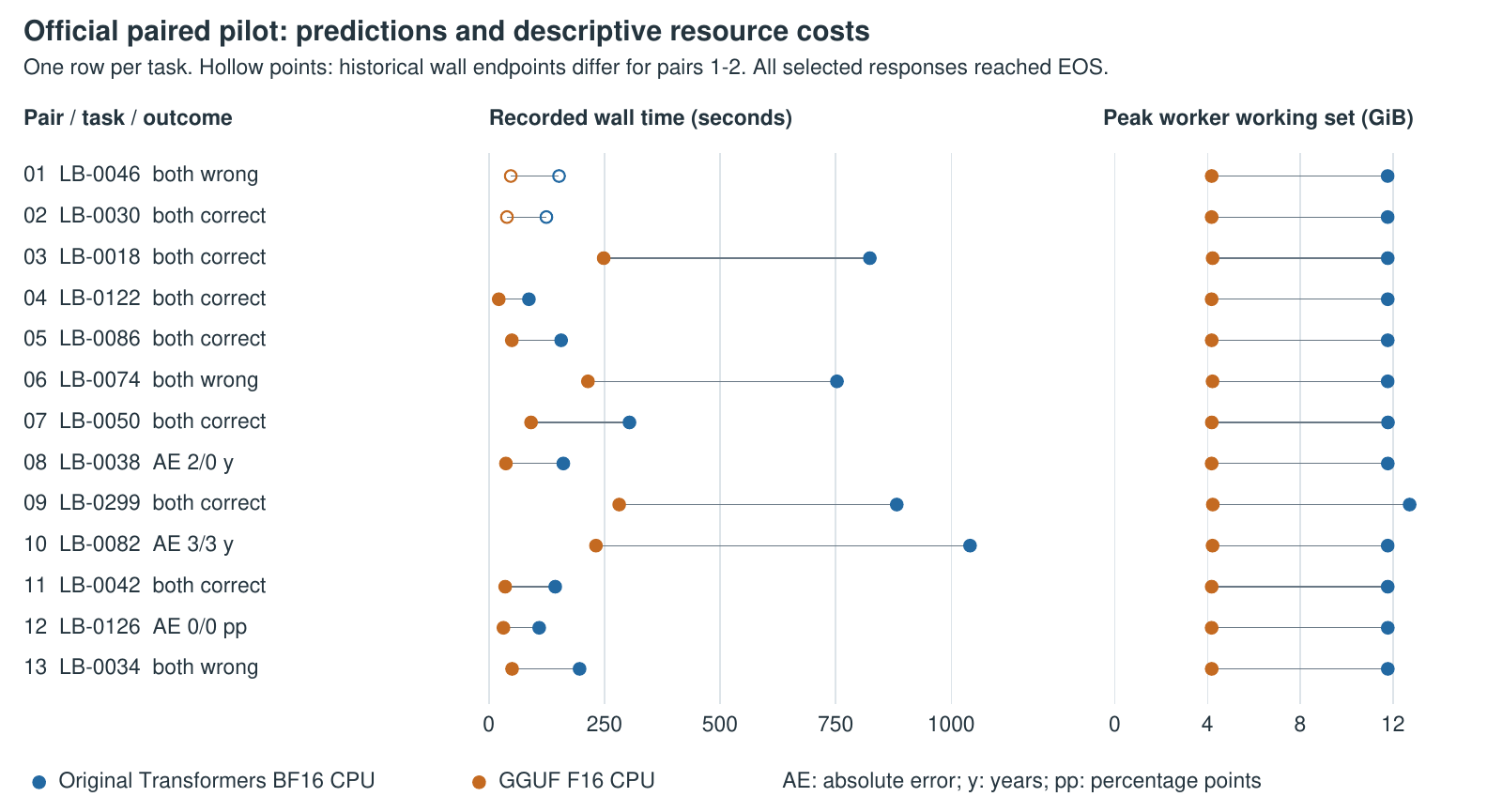}
\caption{Scientific pilot outcomes and all selected resource observations. Lines connect the paired implementations, not controlled speed comparisons. For pairs 1--2 the historical BF16 wall endpoint is the final validated response and the GGUF endpoint is the controller-call interval; pairs 3--13 use process creation through observed exit. Working set is a process observation, not a minimum system-RAM requirement. Source: F02.}
\label{fig:cell}
\end{figure}

The reference and target execute on the same laptop, but different total deadlines, uncontrolled background activity, and historical timing boundaries preclude a controlled speedup claim. The pilot uses logical processors 0--5, which include one P-core pair and four E-core threads; later engineering runs use six P-core threads instead. Pairs 3--13 share a process-creation-to-observed-exit boundary; the following numeric ranges describe pairs 4--13 specifically. In those ten pairs, observed BF16 process times range from 86.48 to 1040.75 seconds and GGUF times from 21.27 to 281.75 seconds. Peak working sets in those runs range from approximately 11.77 to 12.71\,GiB for BF16 and 4.18 to 4.23\,GiB for GGUF.\ev{F02} These measurements support practical execution under the recorded safeguards. They do not identify minimum RAM, because mapped pages, system commit, loading transients, operating-system activity, and the safety reserve also matter.

The pilot supports a bounded statement: the deployed F16 path showed high observed prediction agreement with this identified CPU BF16 reference on the frozen 13-row sample, including shared errors. It does not show that the model is generally correct, that conversion is lossless across all workloads, or that 17 tasks are fully supported. The absence of classification discordance in ten rows cannot establish a two-percentage-point noninferiority margin. Scientific prediction quality remains a constraint on further deployment work rather than an assumed consequence of token agreement.

\section{Engineering Measurements}
\label{sec:engineering}
\subsection{Affinity exploration}
We separately examine whether processor placement changes observed native inference costs on this hybrid CPU. The engineering study labeled E10 has an affinity exploration and a matched callback-profile experiment. Its frozen exploratory study contains 16 completed native runs: two synthetic input lengths, F16 and Q8\_0 artifacts, two affinities, and two repeats. Affinity A is logical processors 0--5; the inspected topology places one P-core's two threads and four E-core threads in this set. Affinity B uses one logical thread on each of six P-cores, [0,10,12,14,16,18]. Compute and batch thread counts remain six. These are ordinary native processes, not the scientific AppContainer executions.

All eight matched affinity pairs have identical output token sequences. The native-reported decode rate increases in both F16 repeats for both input lengths, while the Q8 changes are inconsistent across repeats. For example, the two F16 short-input paired rate ratios are 4.14 and 2.19, while the Q8 short-input ratios are 1.94 and 0.73.\ev{E04} Appendix~\ref{app:affinity} shows all observations. These ratios describe this exploration; they are not stable, controlled speedup estimates. Output lengths differ between some precision conditions, and thermals, effective frequency, and background load are unverified. We neither rank scientific quality from these synthetic prompts nor infer a quantization Pareto frontier.

\subsection{Matched callback binding study}
A later matched-profile study isolates a smaller candidate change: reuse the process-local Windows DLL binding and function signature used by the resource callback. Every invocation still obtains a fresh operating-system resource sample; the candidate does not cache RAM availability, skip checks, or change model weights. This is a repeated-binding optimization, not an inference algorithm.

The completed Stage-B matched-comparison design contains 18 runs: two synthetic inputs, three paths, and three repeats. The paths are a native baseline, a matched Edge backend baseline, and the same backend with binding reuse. They share F16, six P-core threads, 8192 context, F16 KV, and an output limit of 128 tokens. They use matched stopping semantics, including native EOG or caller EOS, with EOS precedence at the budget boundary. This differs from the earlier Cell caller-EOS protocol; the later engineering semantics are not retroactively attributed to the official-task pilot.

The native server and wrapper have different internal timing APIs, so their reported prefill/decode rates are not treated as interchangeable. The common complete-process endpoint is controller start through worker completion and teardown. The two Edge paths also share a generation-function boundary and callback instrumentation. Callback time is already part of inference execution; it must not be added a second time to generation time.

\begin{figure}[t]
\centering\includegraphics[width=\linewidth]{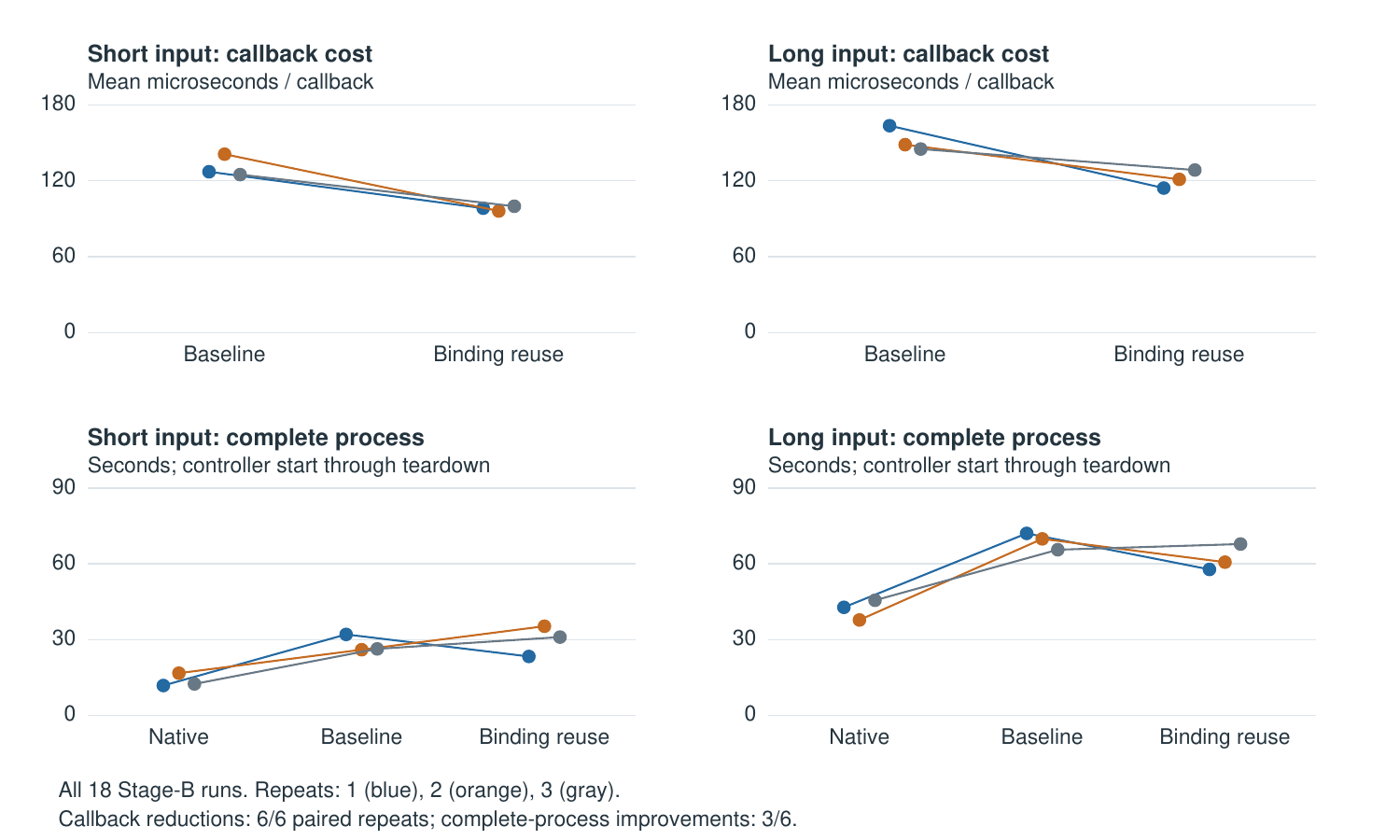}
\caption{All 18 matched Stage-B runs and all 12 Edge callback observations. Colors preserve repeat pairing. The candidate lowers mean callback cost in every pair, but complete-process latency improves in only three of six. Native/wrapper comparisons use the common process boundary; native internal timing and Edge internal timing remain distinct. This experiment uses ordinary processes and does not quantify AppContainer overhead. Source: E01.}
\label{fig:binding}
\end{figure}

All six Edge baseline/candidate pairs retain identical token sequences and end classifications. Short-input runs produce 96 tokens and EOS; long-input runs reach the 128-token budget. Callback counts are identical within pairs: 59,714 per short run and 85,830 per long run. Mean callback cost decreases in all six pairs. The median paired percentage changes are $-22.67\%$ for short inputs and $-18.47\%$ for long inputs. Complete-process changes are mixed: the corresponding medians are $+17.69\%$ and $-13.18\%$, and only three of six individual pairs improve.\ev{E01--E02} Figure~\ref{fig:binding} shows why a favorable local metric is insufficient.

For context, the median process times for native/baseline/candidate are 12.51/26.38/31.04 seconds on the short input and 42.82/69.90/60.69 seconds on the long input. These are descriptive medians of the displayed runs, not a guarantee of ordering in a controlled environment. The recorded candidate initialization is included in its costs. Peak working sets remain around 4.17--4.18\,GiB for the two Edge paths; no meaningful memory reduction is established.

The broader matched-profile ledger contains 25 attempts, 24 model loads, and 22 completed generations, including earlier interface work and Stage-A diagnostics (interface and instrumentation checks preceding the Stage-B matched comparison). The 18 Stage-B observations are the complete planned comparison, not selected best repeats. Earlier cross-window diagnostic successes are not pooled as additional replicates. Temperature and effective-frequency validation were unavailable, energy was not measured, and prior hashing/loading affects cache state.\ev{E02--E03} The result warrants neither a production-speedup claim nor attribution of the remaining gap entirely to one callback.

\subsection{Complete official-input engineering commissioning}
\label{sec:s8k}
A separately frozen S commissioning executes MINI\_0510\_LB-0317 (LB-0299), an official LongevityBench Olink age-pairwise input, once through a protected ordinary-host native server and once through a single AppContainer Edge process. Both use the same pinned GGUF F16 file; C02's complete runtime weight layout remains unresolved, as explained below; this is neither an additional BF16/GGUF pair nor part of the 13-row scientific pilot. The S (short-context) input was selected mechanically as the longest mini input with input length plus 512 at most 8192, breaking ties by case ID; neither Gold nor model outputs entered that rule. The mini pool identifier LB-0317 maps to formal task LB-0299. Pair 9 uses another row of that task, MINI\_0519\_LB-0317 (4899 input tokens), rather than this S row. All 5003 input token IDs match the frozen sequence in both runtime receipts. The 8192 context retains the full input plus 512 output positions (5515 positions reserved). Both runs select raw tokens \texttt{[32,151645]}, reach EOS and exit normally within their 600-second bounds. No Gold was read and no scientific score was produced in this commissioning.\ev{S8K01--S8K18}

\begin{table}[t]
\centering\small
\caption{Single-input S engineering observations, not controlled performance pairs or scientific scores. Working set is an observed process counter, not minimum system RAM. Wall boundaries differ: native includes server cleanup; Edge ends at worker exit. C02 runtime layout is not fully resolved despite pinned F16 file identity. Source identities and recomputation are in the S8K evidence files.}
\label{tab:s8k}
\begin{tabular}{lrr}
\toprule Observation & Native host & Edge AppContainer\\\midrule
Complete input tokens & 5003 & 5003\\
Selected output tokens / output limit & 2 / 512 & 2 / 512\\
Termination & EOS & EOS\\
Recorded wall time (s) & 124.661 & 113.531\\
Process CPU time (s) & 500.953 & 551.703\\
Observed peak working set (GiB) & 4.222 & 4.231\\
\bottomrule\end{tabular}
\end{table}

The native controller interval includes server teardown; the Edge interval starts before process creation and ends at signaled worker exit. The paths differ in isolation and timing boundaries, and cache, background load and temperature were not controlled; no speed ratio is computed. Native prefill is 120.964 seconds under its native timer, while Edge reports 101.046 seconds under a wrapper-wall boundary; these are not interchangeable kernel measurements. Only two tokens were selected, so sustained decode and the worst-case 512-output envelope remain untested. The S configuration uses the six-P-core mask 0x55401, logical processors [0,10,12,14,16,18], distinct from the official-task pilot's 0--5 placement, F16 KV, and native EOG or caller EOS stopping, with no suppression; this later engineering protocol is not retroactively assigned to the original official-task pilot. Edge records twelve same-process synthetic access denials across after-load and after-generation stages. The four-slot commissioning ledger names C01 (native S), C02 (Edge S), C03 (native long input) and C04 (Edge long input). It retains two completed attempts; C03/C04 are unexecuted and 32K resource qualification remains unvalidated.\ev{S8K02--S8K18}

\paragraph{Allocation-log interpretation.}
The C02 allocation receipt sets \texttt{low\_bit\_CPU\_REPACK\_observed=true}, whereas the report describes no low-bit repacking. The decisive raw line says that the named F16 embedding tensor ``(and 310 others) cannot be used with preferred buffer type CPU\_REPACK, using CPU instead.'' This documents rejection of the preferred buffer and fallback for that tensor group, not successful low-bit conversion. The loader identifies F16 file type and the approved model hash; its mapped-model, KV and compute-buffer observations do not independently characterize every runtime weight layout. The flag-generating implementation was not located in the frozen source set inspected. We therefore retain the full-layout interpretation as UNRESOLVED rather than deriving it from either the boolean or private commit. C02's approximately 1.097\,GiB peak private commit is an observation, not proof of tensor precision or absence of repacking. The raw fallback qualifies configuration/performance interpretation without altering the observed two-token output or the separate original-checkpoint pilot.\ev{S8K17--S8K18,RV01--RV03}

\section{Limitations and Failure Boundaries}
\label{sec:limitations}
\paragraph{Scientific scope.}
The pilot tests one row per eligible task from public author-released data. It does not represent the full mini, an independent external cohort, or all 17 tasks. Training exposure is unknown; participant and study dependence is unresolved in parts of the source. Classification counts across heterogeneous tasks are not an official aggregate score. Regression units remain separate, and shared wrong answers are evidence of agreement rather than expertise. The proxy scorer and unverified original evaluation settings further limit reproducibility of the original LongevityBench publication's benchmark values.

\paragraph{Execution coverage.}
Full-input feasibility is both a memory and a time question. In the documented E11 long-context contract (no-model qualification for 32,768 positions), the theoretical F16 KV allocation at 32,768 context is 3.5\,GiB. Adding the F16 model file and a 3\,GiB reserve gives a lower-bound accounting total of about 10.29\,GiB; the analogous Q8 total is about 8.52\,GiB.\ev{L01} These are not validated admission thresholds: compute buffers, repacking, temporary allocations, page residency, and loading peaks remain to be measured. The user-facing model card advertises 32,768 context, while a configuration limit is larger; neither number establishes local runtime readiness. The S commissioning contributes one real 5003-token engineering observation per GGUF F16 path, with only two selected output tokens each. It neither validates the worst-case 512-token output envelope nor establishes general 8K resource safety. The 32K commissioning slots C03/C04 remain \texttt{NOT\_EXECUTED}, with \texttt{RESOURCE\_NOT\_VALIDATED}.

\paragraph{Hardware and timing.}
Only one laptop was measured. BF16 CPU execution may involve implementation-specific kernels or fallbacks; we do not attribute quality differences to CPU use without numerical evidence. Background resource competition, storage/caches, and unreliable thermal observations constrain latency interpretation. A worker working-set peak is not installed-RAM demand or minimum safe RAM. Native, Edge, worker-phase, and controller clocks are reported within their own boundaries. Instrumented results are not uninstrumented performance claims.

\paragraph{Scientific workflow utility.}
Availability and fidelity do not establish that the small model improves a research workflow. In a separate four-case Harrison/Miller evidence pilot (SCI\_S1) \citep{harrison2009,miller2011}, frozen arm-blinded Claude AI re-review yields strict complete-answer item scores of 14/19 for G-only, 14/19 for L-assisted G, and 13/19 for G self-review; lenient scores are 19/19 for each. The small-model-only arm scores 0/9 on its two complete answers, with two additional truncated answers excluded from complete-answer scoring. No reliable unique correct contribution from L is established.\ev{N01,N04--N05} These are correlated development cases and AI judgements, not expert-certified Gold.

A second closed intervention-comparability workflow (LC), using public mouse and fly intervention studies \citep{harrison2019,strong2016,bjedov2010,schinaman2019}, compares L with evidence, L with fixed tool evidence, and tools without L. It likewise does not establish net scientific improvement from adding L. Five of eight model answers are budget-truncated. The original frozen tool-assisted-minus-evidence-only differences are $(-5,0,0,0)$, and tool-assisted-minus-program differences are $(-11,-9,-10,-10)$: B scores below C in all four cases. These are sums of 0--2 rubric points on 7, 5, 6 and 6 common assessable dimensions, not independent observations or percentages. A post-unblinding sensitivity analysis excluding citation support retains 6, 4, 5 and 5 dimensions and yields $(-5,0,0,0)$ and $(-10,-8,-9,-9)$ respectively. NA is excluded, not assigned zero; truncation affects visible-content coverage.\ev{N02--N03} The representation of citation aliases was incomplete in the original review packet, and source and rubric disputes remain unresolved. These limitations prevent treating AI ratings as definitive scientific truth; they do not justify suppressing the negative results. Appendix~\ref{app:negative} preserves the relevant denominators.

\paragraph{AI assistance and evaluation.}
OpenAI Codex assisted code development, experiment organization, evidence preparation, analysis scripts and manuscript drafting/revision. Claude supplied auxiliary academic criticism and the frozen arm-blinded SCI\_S1/LC ratings. The retained records identify these tool families but not exact historical writing/development/review model versions, which are UNKNOWN. These uses differ from the experimental L model and G service alias, whose call settings and available usage are recorded separately. Arm-blinded means answer-arm identities were withheld before ratings were frozen; it does not imply human peer review, independent model families, or concealment of stylistic clues. Review cost and exact Claude version are not established. No human expert approval of the auxiliary references is claimed. AI tools are not authors; the human author remains responsible for checking citations, results and the final manuscript. Structured verified values and UNKNOWN fields should not be overwritten by unchecked model prose.

\paragraph{Relationship to the earlier harness preprint.}
Xu and Chen's separate preprint \citep{xuchen2026} studies harness search, thinking/token budgets, baseline adequacy, injected evaluation defects, GEPA and cross-model/GPU comparisons. It shares the longevity model, public LongevityBench source and four NHANES task types (LB-0030, LB-0034, LB-0042 and LB-0038) with this work. Its published 62-page v2 was inspected, including its scope, authorship and methods. The present paper reports separately identified CPU deployment runs, BF16/GGUF pairing, resource observations and evidence workflows; no GPU/GEPA numerical result from that preprint is used as a new CPU measurement. The earlier PDF does not provide the participant split manifests needed to certify row-level disjointness, so exact sample overlap remains UNRESOLVED. Shared public sources are not an independent external validation. The earlier paper retains its original authors, Bowen Xu and Boyu Chen.

\section{Conclusion}
We demonstrate actual CPU-only execution of a released longevity-specialized language model on a consumer laptop and report a traceable initial comparison against the published checkpoint loaded as BF16 on CPU. The 13-row official-task pilot shows identical classification correctness under frozen proxy scoring, with 12/13 exact output-token matches of short answers. LB-0038 is the sole different prediction; the GGUF number happens to be closer to that row's reference, without establishing a beneficial conversion effect. It also preserves a historical timeout and substantial absolute scientific error. The evidence supports deployment feasibility and preliminary fidelity, not comprehensive equivalence or noninferiority. Separate unscored S commissioning completes one official 5003-token Olink input through both GGUF F16 paths within 600 seconds; the matching two-token EOS responses do not establish scientific correctness or general 8K/32K qualification.

Full-input accounting identifies the next deployment boundary: four long-omics task groups comprise 26.24\% of mini records but 85.55\% of input tokens. This is a token-load result, not a measured runtime decomposition. Repeated engineering observations show that lower callback cost need not yield stable end-to-end benefit. As a secondary scientific-utility limitation, the closed evidence-workflow evaluations establish no reliable positive L increment. The next evidentiary priority is a prospectively frozen, larger task-stratified paired comparison with adequate independent units and validated long-context execution where needed. No such expanded experiment is implied by this manuscript. The practical result is a working local system with measured limits and quality checks, rather than a speed claim substituting for scientific correctness.

\section*{Funding}
This research received no external funding. All research and computational expenses were personally supported by the author.

\section*{Declaration of Competing Interests}
The author declares no competing interests.

\FloatBarrier
\label{main_end}
\clearpage
\bibliographystyle{unsrtnat}
\bibliography{references}
\clearpage
\appendix

\section{Artifact Identities and Reproduction Contract}
\label{app:identity}
The local audit bundle contains \texttt{CLAIMS\_TO\_EVIDENCE\_UPDATED.csv}, sanitized numerical data, plotting scripts, raw selected official-task outputs, source identities, and the manuscript source. The evidence identifiers used in captions resolve to the logical paths and SHA-256 values in \texttt{data/source\_catalog.json}. The coordinator-only absolute-path receipt list is excluded from the release candidate. Presentation values are recomputed from the frozen evidence identified below.

\paragraph{Model and dataset revisions.}
The official dataset revision is \texttt{0b6bab2ac5de29b0ad4fcbf062022a6b1c742e9f}. The original model revision is \texttt{708c97175f6a2b18057a8d2adbb55ecb0dce7175}; its published weight-file SHA-256 is:
\begin{quote}\small\ttfamily
\seqsplit{bf6af023113166cb9b06cd29794b2a73640d42b6dc4496637bc812e8bfc04089}
\end{quote}
The third-party GGUF revision is \texttt{1edba11bf2892a79b7e2f34041742ab8397d8716}. The F16 file has 4,069,679,872 bytes and SHA-256:
\begin{quote}\small\ttfamily
\seqsplit{2386d0dcb718af758a70d88de1e43a419bb0bf66ed197e7afdcc6e78df996a27}
\end{quote}
The Q8\_0 file used only in the affinity exploration has 2,165,039,872 bytes and SHA-256:
\begin{quote}\small\ttfamily
\seqsplit{73a2287c3a71faa677f0e74954432c5b5c9daa565576d973c929089ad9c3634c}
\end{quote}
The loaded BF16 head SHA-256 is:
\begin{quote}\small\ttfamily
\seqsplit{f08304bae00419273b10ed13669fd646c24930860f47f99d3b485a20e7bef40a}
\end{quote}
The independent loaded BF16 embedding SHA-256 is:
\begin{quote}\small\ttfamily
\seqsplit{c83e00ac820349a4aac0392eb4799b2860203f4a47a02be65218ab943d54c4b8}
\end{quote}
The scientific GGUF entry is the frozen E94 v6 deadline version; its code, tokenizer, configuration and mapped DLL identities are listed per selected pair in \texttt{data/runtime\_asset\_identities.json}. The E10 profile candidate is a separate version. The manuscript uses historical verified identities; it does not rehash or reload multi-gigabyte model assets. Runtime artifacts would require fresh file identities and authorization at any future execution location.

\paragraph{Code and Data Availability.}
The v1 manuscript source distribution contains the TeX source, bibliography, five figures and the table inputs needed to compile the paper. The complete Harness/Edge execution repositories, raw private run logs, model weights, inference DLLs and the complete LongevityBench dataset are not distributed. Upstream model, benchmark, third-party GGUF and inference implementations are cited at pinned revisions; no public project repository or archival software DOI is asserted. Artifact paths elsewhere in this paper identify retained provenance records and are not promises that those records are included in the manuscript source distribution.

The benchmark card lists CC BY-NC 4.0 with underlying source-specific conditions; the model and third-party GGUF cards list CC BY-ND 4.0. The selected reference values and derived predictions in Table~\ref{tab:pilot} are attributed to that benchmark and this study respectively. These notices do not grant blanket redistribution rights or imply upstream endorsement. Full-text scientific evidence packages, private evaluation material and machine-identifying logs are excluded.

\paragraph{Reproduction scope.}
The source distribution permits compilation of the supplied figures and tables. Presentation-generation scripts, their sanitized observation inputs and the detailed claim/source catalogue are retained in the author's local audit materials; they are not a public release of the runtime. Re-running models requires the upstream licensed assets, pinned inputs, compatible CPU backends, process isolation, approved memory/commit budgets and a separate execution budget.

\section{Complete Workload Accounting}
\label{app:workloads}
The following table includes all formal tasks and excludes \texttt{extra}. The final column counts mini rows with \emph{input plus 512} at most 8192. All 728 mini records fit the arithmetic 32,768 condition. Lengths include the frozen task rendering; they are not raw feature counts. RNA and protein describe the supplied task representation, not raw-data processing performed by our system.

\begingroup\scriptsize
\setlength{\tabcolsep}{3pt}
\begin{longtable}{rp{0.29\linewidth}rrrrr}
\caption{Full formal task accounting from W01--W02.}\\
\toprule Task & Supplied task & Full rows & Mini rows & Input range & Mini token load & 8K eligible\\\midrule\endfirsthead
\toprule Task & Supplied task & Full rows & Mini rows & Input range & Mini token load & 8K eligible\\\midrule\endhead
\input{tables/workload_rows.tex} 
\bottomrule\end{longtable}
\endgroup

No row in this table implies donor independence. Different task formulations may refer to the same source cohort, measurements, participant, or experimental comparison. The mini is also nested within the full benchmark, and some small intervention tasks retain their entire available row set. A larger study must keep source clusters and overlapping records together for uncertainty estimation, or explicitly label dependence unresolved. The pilot is permanently excluded from any future prospectively designated confirmation set.

The planned, unexecuted scientific noninferiority criteria retain their original thresholds: at most a two-percentage-point classification-accuracy loss, one-year age-MAE increase, two-percentage-point lifespan-MAE increase and at most 5\% relative increase where defined, and one-percentage-point valid-output coverage loss. The present data cannot test these margins. No margin is relaxed to convert the pilot into a pass. Future task-wise paired uncertainty must respect clusters, missing outputs, and heterogeneous units; a model's invalid answer and an engineering failure should remain distinguishable.

\section{Complete Official-Task Resource and Attempt Accounting}
\label{app:resources}
Table~\ref{tab:resources} lists both selected executions for every row. GiB means $2^{30}$ bytes. Working set and private commit are process counters, not interchangeable memory concepts. Pair 3 also has a retained earlier BF16 600-second timeout, which has no scientific score and is not a second independent task. The total attempt count is 27, not 26. The original 26-attempt plan received one explicit replacement authorization; no additional retry was hidden.

\begingroup\small
\begin{longtable}{rlrrrrr}
\caption{Selected execution resources (F02). Complete attempts are enumerated in \texttt{data/cell\_pilot.json}; the historical timeout is retained there.}\label{tab:resources}\\
\toprule Pair & Path & Deadline (s) & Recorded wall (s) & Peak WS (GiB) & Peak private (GiB) & Output tokens\\\midrule\endfirsthead
\toprule Pair & Path & Deadline (s) & Recorded wall (s) & Peak WS (GiB) & Peak private (GiB) & Output tokens\\\midrule\endhead
\input{tables/resource_rows.tex} 
\bottomrule\end{longtable}
\endgroup

For pairs 1--2, BF16 wall time ends at \texttt{FINAL\_PASS}, before observed process exit; GGUF uses a controller-call interval. The later rows share process-creation-to-observed-exit timing. None is thermally controlled. The output sequences contain only a few selected tokens including EOS, so these rows are unsuitable for estimating sustained long-output decode performance. Raw text and token lists are included to distinguish the parsed class or number from special-token termination.

The original 600-second timeout for the 3967-token third input was a completion failure, not a model prediction. Its later completion shows why full-input support cannot be judged from a context-capacity number alone. However, changing a deadline creates a different execution allowance; the longer BF16 allowance and 600-second GGUF allowance must remain visible rather than supporting a controlled speed ratio.

\section{All Engineering Repeats and Timing Semantics}
\label{app:affinity}
\begin{figure}[ht]
\centering\includegraphics[width=\linewidth]{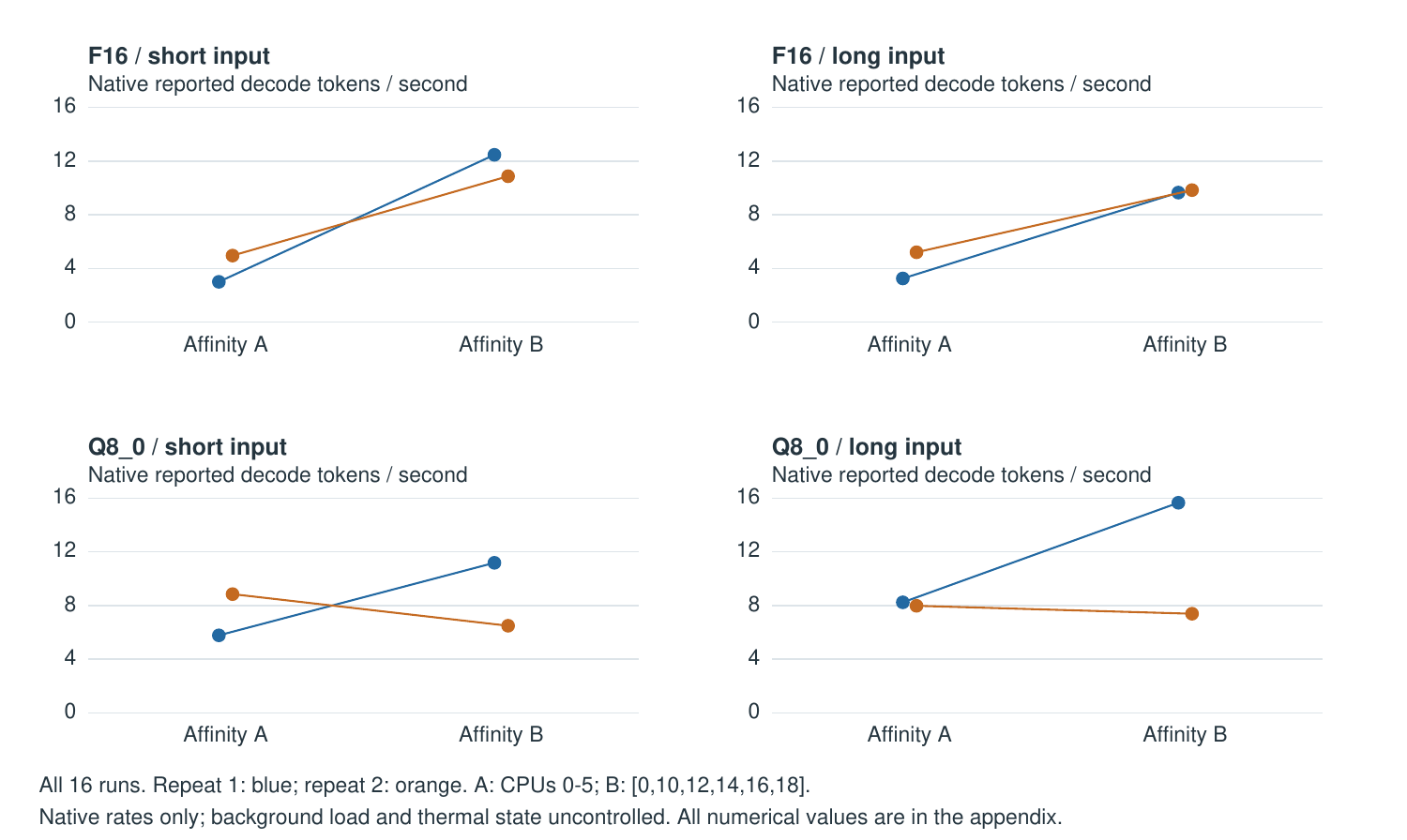}
\caption{Every affinity exploration decode observation, paired by input/model/repeat. Rates use the native counter definition, \texttt{1000*(predicted\_n-1)/predicted\_ms}, not the Edge wrapper wall-clock convention. These exploratory changes are not controlled acceleration results. Source: E04.}
\end{figure}

\begingroup\small
\begin{longtable}{llclrrrrr}
\caption{All 16 completed affinity runs. Prefill and decode are native-reported tokens/s; wall includes teardown. Two startup failures before this completed series remain in the historical source and are not model generations.}\\
\toprule Run & Model & Input & Affinity & Repeat & Prefill & Decode & Wall (s) & Output\\\midrule\endfirsthead
\toprule Run & Model & Input & Affinity & Repeat & Prefill & Decode & Wall (s) & Output\\\midrule\endhead
\input{tables/affinity_rows.tex} 
\bottomrule\end{longtable}
\endgroup

The affinity exploration records eight EOS completions and eight budget endings. Affinity pairs preserve selected token sequences, while synthetic tasks and different precision outputs do not supply scientific noninferiority evidence. Hash verification and repeated model access can warm the filesystem cache; no cold-start claim is made.

For the matched-profile study, N denotes native baseline, B the matched Edge baseline, and R binding reuse. The paths run in ordinary processes. All use the matched stop convention, and each input produces the same selected length across the three paths. CPU seconds and process wall time measure different quantities on a multithreaded processor. A callback's cumulative cost is nested in generation and must not be added to it.

\begingroup\small
\setlength{\tabcolsep}{4pt}
\begin{longtable}{llccrrrrr}
\caption{All 18 Stage-B runs (E01). Callback is mean microseconds per call; -- means not an equivalent native callback measurement.}\\
\toprule Run & Input & Path & Repeat & Process (s) & Callback ($\mu$s) & CPU (s) & Peak WS (GiB) & Output\\\midrule\endfirsthead
\toprule Run & Input & Path & Repeat & Process (s) & Callback ($\mu$s) & CPU (s) & Peak WS (GiB) & Output\\\midrule\endhead
\input{tables/binding_rows.tex} 
\bottomrule\end{longtable}
\endgroup

The comparison is deliberately descriptive. Three repeats per input, uneven background competition, absent reliable temperature readings, and unverified effective frequency cannot support a stable acceleration claim. No energy measurement or minimum-memory result is inferred. The optimization preserves fresh resource sampling but has not been promoted to a scientifically validated replacement for the earlier runtime.

\section{Auxiliary Negative Scientific-Workflow Evidence}
\label{app:negative}
The two auxiliary studies ask questions different from deployment fidelity. They use related public evidence cases and frozen AI-only review, not the official LongevityBench task proxy. Their findings neither invalidate nor prove the official-task comparison. They are included because a deployable, behavior-preserving small model is not automatically a useful final scientific conclusion layer.

\paragraph{SCI\_S1.}
The four arms are G-only; L clues plus deterministic tools then G; G independent answer followed by a separate self-review; and L-only. G is the approved \texttt{glm-5.3-flash} service alias, not a weight-identifiable reference. A later arm-blinded AI review was frozen before coordinator unblinding. No independent human expert approval was obtained. The original non-blind AI item scores for the first three arms were 18/19, 17/19 (18/19 under a lenient aggregation interpretation), and 18/19. These were not overwritten by the later review. The frozen anonymous review gives 14/19, 14/19, and 13/19 strictly, and 19/19 each leniently; the sensitivity to wording is material.

\begin{table}[ht]
\centering\small
\caption{SCI\_S1 arm-blinded AI review of complete answers. Scores count rubric items, not independent experiments. Truncated prefixes remain separate. Source: N01.}
\begin{tabular}{lrrl}
\toprule Arm & Strict & Lenient & Complete-answer eligibility\\\midrule
G only & 14/19 & 19/19 & Four cases\\
L + tool + G & 14/19 & 19/19 & Four cases\\
G self-review & 13/19 & 19/19 & Four cases\\
L only & 0/9 & 0/9 & Two complete; two truncated\\
\bottomrule\end{tabular}
\end{table}

The record supports that G can reject or correct misleading L material; it does not establish an L-specific benefit. Correcting an added error is not a net gain over G alone. Source-scope disagreements and strict-versus-lenient wording decisions remain AI judgements. The reviewer is Claude; its exact model version and review cost are not established.

\paragraph{LC.}
Four intervention-comparability cases compare evidence-only L (A), the same L with fixed deterministic results (B), and deterministic evidence tools without L (C). All eight model attempts complete engineering execution; five outputs end at their token budget. Untruncated coverage is 2/4 for A and 1/4 for B; all four C artifacts are complete program outputs, not automatically scientifically correct answers.

The frozen review has 84 records, 78 numerical ratings and six NA values. It flags 46 severe-error rating records affecting eight answers, conservatively grouped into 36 within-answer assertion groups. These are neither 46 independent errors nor 36 independent experiments. Seven severe-omission records affect five answers; C has three such records across two answers despite having no ERROR label. Different NA denominators are not ranked by percentages.

\begin{table}[ht]
\centering\small
\caption{LC common-dimension raw score differences. The citation-excluded analysis was post hoc, after unblinding, and does not replace the original review. No NA is recoded as zero. Sources: N02--N03.}
\begin{tabular}{lrrrr}
\toprule Case & Original B--A & Original B--C & Excluding citation B--A/B--C & Dimensions: original/retained\\\midrule
LC01 & $-5$ & $-11$ & $-5/-10$ & 7/6\\
LC02 & $0$ & $-9$ & $0/-8$ & 5/4\\
LC03 & $0$ & $-10$ & $0/-9$ & 6/5\\
LC04 & $0$ & $-10$ & $0/-9$ & 6/5\\
\bottomrule\end{tabular}
\end{table}

The model could see compact E/Q/R/O evidence aliases that the original review package omitted. The subsequent crosswalk establishes traceability, not automatic support for a scientific claim. A citation-format violation, a traceable source, and a supported inference are distinct questions. Excluding the citation dimension cannot rule out effects on other ratings or resolve original-text access failures, control matching, dose/aggregation disputes, and rubric ambiguities. Stylistic and tool-trace differences may reveal arm identity despite randomized answer identifiers. No new source adjudication or re-review was performed to improve the results.

\section{Evidence Index}
S8K01--S8K18 identify the commissioning report, input/output receipts, timing/resource logs and attempt ledgers in \path{data/s8k_source_receipts.json}; \path{data/s8k_commissioning.json} contains sanitized observations. The raw allocation fallback is interpreted in Section~\ref{sec:s8k}. Workflow records WF01--WF10 resolve to \path{HARNESS_EVIDENCE_LOCATORS.csv} and \path{data/harness_workflow_sources.json}, which provide exact logical paths, frozen versions and source hashes.

\label{app:evidence}
Every empirical table and figure is generated from a named frozen source group. The detailed CSV also binds individual claims to source SHA, version, locator, calculation method, and valid interpretation. The following compact index gives orientation; complete hashes and logical repository paths are retained in the author's audit catalogue. Version + SHA means the Edge Git commit was not independently established, not that file identity was omitted.

\begingroup\scriptsize
\setlength{\tabcolsep}{4pt}
\begin{longtable}{lp{0.67\linewidth}l}
\caption{Frozen source groups used in this manuscript.}\\
\toprule ID & File & Commit or identity\\\midrule\endfirsthead
\toprule ID & File & Commit or identity\\\midrule\endhead
\input{tables/source_rows.tex} 
RV01--RV03 & \path{data/review_clarification_sources.json}: raw allocation fallback, mechanical S selection and public input identity & Version + SHA\\
WF01--WF10 & \path{HARNESS_EVIDENCE_LOCATORS.csv}; \path{data/harness_workflow_sources.json}: source/evidence store, bridge, tools and workflow linkage & Version + SHA\\
S8K01--S8K18 & \path{data/s8k_source_receipts.json}: commissioning report, raw responses, input identity, resources, allocation receipt and attempt ledger & Version + SHA\\
\bottomrule\end{longtable}
\endgroup

The source catalogue distinguishes public upstream objects, frozen private execution records and sanitized presentation data. A source identifier establishes traceability to the stated record; it does not independently establish biological validity, causal support or redistribution rights.

\end{document}

%% file: tables/cell_rows.tex
01 & LB-0046 & 613 & C & A & A & 0/0 & class & yes \\
02 & LB-0030 & 511 & A & A & A & 1/1 & class & yes \\
03 & LB-0018 & 3967 & A & A & A & 1/1 & class & yes \\
04 & LB-0122 & 168 & B & B & B & 1/1 & class & yes \\
05 & LB-0086 & 685 & A & A & A & 1/1 & class & yes \\
06 & LB-0074 & 3813 & B & D & D & 0/0 & class & yes \\
07 & LB-0050 & 1144 & B & B & B & 1/1 & class & yes \\
08 & LB-0038 & 459 & 33 & 31.0 & 33.0 & 2/0 & years & no \\
09 & LB-0299 & 4899 & B & B & B & 1/1 & class & yes \\
10 & LB-0082 & 3772 & 49 & 46.0 & 46.0 & 3/3 & years & yes \\
11 & LB-0042 & 583 & A & A & A & 1/1 & class & yes \\
12 & LB-0126 & 346 & +60.0\% & 60.0 & 60.0 & 0/0 & pp & yes \\
13 & LB-0034 & 900 & B & A & A & 0/0 & class & yes \\

%% file: tables/workload_rows.tex
LB-0002 & GEO DNAm Age / Multiclass & 500 & 45 & 28194--31979 & 1,346,658 & 0 \\
LB-0006 & GEO DNAm Age / Pairwise & 500 & 45 & 22063--27857 & 1,107,749 & 0 \\
LB-0010 & GEO DNAm Age / Regression & 500 & 45 & 28108--31518 & 1,347,050 & 0 \\
LB-0014 & GTEx RNA Age / Multiclass & 900 & 56 & 25764--26997 & 1,470,963 & 0 \\
LB-0018 & GTEx RNA Age / Pairwise & 900 & 45 & 3922--4230 & 183,222 & 45 \\
LB-0030 & NHANES Age / Multiclass & 4206 & 45 & 260--515 & 21,615 & 45 \\
LB-0034 & NHANES Age / Pairwise & 2102 & 45 & 821--917 & 38,953 & 45 \\
LB-0038 & NHANES Age / Regression & 4206 & 45 & 236--474 & 19,891 & 45 \\
LB-0042 & NHANES Mortality / Binary & 4206 & 45 & 421--722 & 27,292 & 45 \\
LB-0046 & NHANES Mortality / Multiclass & 1363 & 45 & 344--769 & 28,377 & 45 \\
LB-0050 & NHANES Mortality / Pairwise & 3889 & 45 & 889--1332 & 51,858 & 45 \\
LB-0074 & Olink protein Age / Multiclass & 93 & 40 & 3783--3814 & 151,959 & 40 \\
LB-0082 & Olink protein Age / Regression & 93 & 40 & 3742--3773 & 150,308 & 40 \\
LB-0086 & OpenGenes Expression / binary\_masked & 332 & 45 & 167--1101 & 27,548 & 45 \\
LB-0122 & SynergyAge Lifespan / Pairwise (minimal) & 26 & 26 & 122--241 & 3,881 & 26 \\
LB-0126 & SynergyAge Lifespan / Regression & 26 & 26 & 341--770 & 12,867 & 26 \\
LB-0299 & Olink protein Age / Pairwise & 1615 & 45 & 2578--5003 & 172,709 & 45 \\

%% file: tables/resource_rows.tex
01 & BF16 & 600 & 151.61 & 11.767 & 16.244 & 2 \\
01 & F16 & 600 & 47.24 & 4.179 & 1.088 & 2 \\
02 & BF16 & 600 & 124.27 & 11.768 & 16.245 & 2 \\
02 & F16 & 600 & 38.92 & 4.178 & 1.087 & 2 \\
03 & BF16 & 2400 & 823.97 & 11.771 & 16.247 & 2 \\
03 & F16 & 600 & 248.24 & 4.219 & 1.102 & 2 \\
04 & BF16 & 2400 & 86.48 & 11.771 & 16.247 & 2 \\
04 & F16 & 600 & 21.27 & 4.177 & 1.087 & 2 \\
05 & BF16 & 2400 & 156.16 & 11.770 & 16.246 & 2 \\
05 & F16 & 600 & 49.59 & 4.180 & 1.088 & 2 \\
06 & BF16 & 2400 & 752.83 & 11.769 & 16.245 & 2 \\
06 & F16 & 600 & 214.17 & 4.216 & 1.101 & 2 \\
07 & BF16 & 2400 & 304.01 & 11.781 & 16.258 & 2 \\
07 & F16 & 600 & 91.09 & 4.183 & 1.090 & 2 \\
08 & BF16 & 2400 & 160.89 & 11.773 & 16.251 & 3 \\
08 & F16 & 600 & 36.77 & 4.178 & 1.087 & 3 \\
09 & BF16 & 2400 & 882.23 & 12.714 & 16.246 & 2 \\
09 & F16 & 600 & 281.75 & 4.227 & 1.105 & 2 \\
10 & BF16 & 2400 & 1040.75 & 11.769 & 16.245 & 3 \\
10 & F16 & 600 & 231.47 & 4.216 & 1.101 & 3 \\
11 & BF16 & 2400 & 143.42 & 11.770 & 16.246 & 2 \\
11 & F16 & 600 & 35.14 & 4.179 & 1.088 & 2 \\
12 & BF16 & 2400 & 108.72 & 11.773 & 16.249 & 7 \\
12 & F16 & 600 & 31.38 & 4.177 & 1.087 & 7 \\
13 & BF16 & 2400 & 196.06 & 11.774 & 16.251 & 2 \\
13 & F16 & 600 & 50.06 & 4.180 & 1.090 & 2 \\

%% file: tables/affinity_rows.tex
R01 & F16 & short & A & 1 & 16.24 & 3.01 & 41.23 & 96 \\
R02 & F16 & short & B & 1 & 119.50 & 12.47 & 11.07 & 96 \\
R03 & Q8\_0 & short & A & 1 & 22.86 & 5.77 & 10.48 & 30 \\
R04 & Q8\_0 & short & B & 1 & 26.82 & 11.18 & 7.27 & 30 \\
R05 & F16 & long & A & 1 & 23.55 & 3.26 & 98.26 & 128 \\
R06 & F16 & long & B & 1 & 33.05 & 9.66 & 55.37 & 128 \\
R07 & Q8\_0 & long & A & 1 & 32.14 & 8.23 & 57.83 & 128 \\
R08 & Q8\_0 & long & B & 1 & 33.03 & 15.65 & 49.36 & 128 \\
R09 & Q8\_0 & long & B & 2 & 63.49 & 7.38 & 39.91 & 128 \\
R10 & Q8\_0 & long & A & 2 & 32.63 & 7.97 & 57.83 & 128 \\
R11 & F16 & long & B & 2 & 55.19 & 9.84 & 39.62 & 128 \\
R12 & F16 & long & A & 2 & 29.27 & 5.21 & 72.27 & 128 \\
R13 & Q8\_0 & short & B & 2 & 31.33 & 6.49 & 8.62 & 30 \\
R14 & Q8\_0 & short & A & 2 & 35.81 & 8.85 & 7.67 & 30 \\
R15 & F16 & short & B & 2 & 110.63 & 10.88 & 12.44 & 96 \\
R16 & F16 & short & A & 2 & 27.92 & 4.97 & 24.88 & 96 \\

%% file: tables/binding_rows.tex
B01 & short & N & 1 & 11.875 & -- & 54.84 & 4.160 & 96 \\
B02 & long & R & 1 & 57.816 & 114.28 & 245.56 & 4.182 & 128 \\
B03 & short & B & 1 & 32.095 & 127.19 & 90.00 & 4.168 & 96 \\
B04 & long & B & 1 & 72.059 & 163.61 & 267.67 & 4.181 & 128 \\
B05 & short & R & 1 & 23.378 & 98.35 & 107.09 & 4.167 & 96 \\
B06 & long & N & 1 & 42.816 & -- & 186.47 & 4.174 & 128 \\
B07 & short & B & 2 & 26.046 & 141.08 & 119.73 & 4.167 & 96 \\
B08 & long & N & 2 & 37.812 & -- & 180.53 & 4.174 & 128 \\
B09 & short & R & 2 & 35.340 & 96.12 & 73.23 & 4.167 & 96 \\
B10 & long & R & 2 & 60.685 & 121.17 & 249.58 & 4.181 & 128 \\
B11 & short & N & 2 & 16.769 & -- & 54.86 & 4.160 & 96 \\
B12 & long & B & 2 & 69.897 & 148.61 & 253.41 & 4.181 & 128 \\
B13 & short & R & 3 & 31.041 & 99.88 & 77.55 & 4.167 & 96 \\
B14 & long & B & 3 & 65.609 & 145.18 & 223.89 & 4.181 & 128 \\
B15 & short & N & 3 & 12.506 & -- & 56.86 & 4.160 & 96 \\
B16 & long & N & 3 & 45.593 & -- & 141.53 & 4.174 & 128 \\
B17 & short & B & 3 & 26.376 & 124.93 & 111.94 & 4.167 & 96 \\
B18 & long & R & 3 & 67.844 & 128.55 & 252.17 & 4.181 & 128 \\

%% file: tables/source_rows.tex
F01 & AUDIT\_RESULTS.json & f017eac \\
F02 & OBSERVED\_RESOURCE\_DATA.json & f017eac \\
F03 & ATTEMPT\_LEDGER\_27.json & f017eac \\
F04 & RECEIPT\_COMPLETENESS.json & f017eac \\
W01 & OFFICIAL\_17\_TASK\_MANIFEST.json & b1364a7 \\
W02 & CONTEXT\_COVERAGE.json & b1364a7 \\
M01 & MODEL\_IDENTITIES.json & b1364a7 \\
M02 & PAIRED\_PROTOCOL.json & b1364a7 \\
W03 & SCORER\_AND\_REPRODUCTION\_LIMITS.json & b1364a7 \\
E01 & ALL\_STAGE\_B\_MEASUREMENTS.json & version + SHA \\
E02 & RECONCILED\_RESULTS.json & version + SHA \\
E03 & STAGE\_A\_COMPLETE.json & version + SHA \\
E04 & PAIRED\_RESULTS.json & version + SHA \\
E05 & PROTOCOL.json & version + SHA \\
H01 & INITIAL\_ADMISSION.json & version + SHA \\
L01 & E11\_INTAKE\_RESULT.json & bc9db1a \\
N01 & SCI\_S1\_UNBLINDED\_AI\_RESULTS.csv & d3c0f72 \\
N02 & POST\_HOC\_CITATION\_EXCLUDED\_SENSITIVITY.json & 1ee0a7c \\
N03 & PRESERVED\_LIMITATIONS\_AND\_COUNTS.json & 1ee0a7c \\
R01 & dataset\_README.md & b1364a7 \\
R02 & model\_card\_pinned.md & b1364a7 \\
R03 & longeclaw\_README.md & b1364a7 \\
R04 & paper\_pubmed.html & b1364a7 \\
E06 & MATCHED\_PROFILE\_REPORT.md & version + SHA \\
E07 & EXPLORATORY\_REPORT.md & version + SHA \\
N04 & SCI\_S1\_SCIENTIFIC\_AND\_SYSTEM\_DECISION.md & d3c0f72 \\
N05 & SCI\_S1\_STRICT\_LENIENT\_COMPARISON.md & d3c0f72 \\
N06 & LC\_V2\_CLOSEOUT.md & 1ee0a7c \\
W04 & OFFLINE\_PREPARATION\_RECEIPT.json & b1364a7 \\